\documentclass[sigconf]{acmart}

\usepackage{tikz}
\usetikzlibrary{arrows.meta,positioning,calc,fit,backgrounds,patterns}
\usepackage{pgfplots}
\pgfplotsset{compat=1.18}
\usepgfplotslibrary{groupplots}
\newcommand{\walletEsSignUs}{120}
\newcommand{\walletSdjwtPresentMs}{0.7}
\newcommand{\walletBbsProofMs}{6.7}
\newcommand{\walletBbsVerifyMs}{7.3}

\newcommand{\walletStressMinStates}{7}
\newcommand{\walletStressMinUs}{144}
\newcommand{\walletStressMaxStates}{2{,}047}
\newcommand{\walletStressMaxMs}{23}
\newcommand{\walletContextDevice}{iPhone 13 Pro}

\usepackage{tabularx}
\usepackage{xspace}
\usepackage{enumitem}

\newcommand{\sysname}{\textsc{SovereignSteps}\xspace}
\newcommand{\act}[1]{\texttt{\small #1}}
\newcommand{\code}[1]{\texttt{\small #1}}

\definecolor{myblue}{HTML}{003B5C}
\definecolor{mygreen}{HTML}{356B52}
\definecolor{myorange}{HTML}{B56F2A}
\definecolor{slate}{HTML}{5D6871}
\definecolor{myred}{HTML}{A04747}

\newcommand{\numAdv}{22}

\newcommand{\numNeg}{19}

\newcommand{\numNegExclusive}{18}

\newcommand{\pySignMs}{3.8}
\newcommand{\pyCompileCvMaxPercent}{15}
\newcommand{\pyValidateCvMaxPercent}{5}

\newcommand{\compSizeMin}{2.3}
\newcommand{\compSizeMax}{3.3}
\newcommand{\compSizeJwsMin}{1.6}
\newcommand{\compSizeJwsMax}{2.5}
\newcommand{\compCvMaxPercent}{27}

\newcommand{\walletDevice}{iPhone 13 Pro}
\newcommand{\walletOS}{26.6.2}
\newcommand{\walletBuild}{release}

\newcommand{\walletDriverStepMs}{0.5}

\newcommand{\walletVerifyUs}{70}

\newcommand{\walletCheckinInstallUs}{368}
\newcommand{\walletProtoInstallUs}{1{,}987}

\newcommand{\walletProtoStatechartKB}{6.7}

\newcommand{\walletCoreCvPercent}{9}
\newcommand{\walletProtoStepCvPercent}{14}
\newcommand{\walletEsCvPercent}{18}

\copyrightyear{2027}
\acmYear{2027}
\setcopyright{cc}
\setcctype{by}
\acmConference[SAC '27]{The 42nd ACM/SIGAPP Symposium on Applied Computing}{April 05--09, 2027}{Gwangju, Republic of Korea}
\acmBooktitle{The 42nd ACM/SIGAPP Symposium on Applied Computing (SAC '27), April 05--09, 2027, Gwangju, Republic of Korea}
\acmDOI{10.1145/3863959.3873383}
\acmISBN{979-8-4007-3136-5/2027/04}

\begin{document}

\title{\textsc{\sysname}: Provider-Updatable Business Processes in Mobile Identity Wallets}

% Keep one author/email entry per person for ACM metadata.
\author{Patrick Herbke}
\orcid{0000-0001-9649-2975}
\affiliation{\institution{Technische Universit\"at Berlin}\city{Berlin}\country{Germany}}
\email{p.herbke@tu-berlin.de}

\author{Wolf Rieder}
\orcid{0009-0001-4932-9814}
\affiliation{\institution{Technische Universit\"at Berlin}\city{Berlin}\country{Germany}}
\email{w.rieder@tu-berlin.de}

\author{Sid Lamichhane}
\orcid{0009-0000-5845-7060}
\affiliation{\institution{Technische Universit\"at Berlin}\city{Berlin}\country{Germany}}
\email{lamichhane@tu-berlin.de}

\author{Axel K\"upper}
\orcid{0000-0002-4356-5613}
\affiliation{\institution{Technische Universit\"at Berlin}\city{Berlin}\country{Germany}}
\email{axel.kuepper@tu-berlin.de}

\renewcommand{\shortauthors}{Herbke et al.}

\begin{abstract}
Mobile identity wallets let users present credentials, make payments, and receive access keys. Service providers change the order and conditions of these operations as requirements evolve. Embedding process logic in wallet software couples changes to wallet releases. Downloaded logic must not bypass wallet policy or holder authorization. We present \sysname, which compiles restricted process models into signed packages executed in the end user's wallet. At admission, the wallet authenticates each package, permits only operations granted to its publisher, and checks control flow, expiry, and version. We evaluated hotel check-in and checkout. The validator rejected 22 targeted mutations testing authentication, permissions, structure, and lifecycle checks. The compiler rejected 19 unsupported models. Processing a scripted outcome, including revalidation and storage, took a median of 0.5\,ms on an iPhone~13~Pro. Moving remote credential presentation ahead of the local reservation check meant the wallet could no longer deny check-in offline. Under the existing grant, the wallet admitted 13 of 15 updates across seven of eight change classes. \sysname let the hotel change credential requirements and reorder permitted operations while keeping the same wallet version.
\end{abstract}




\setlength{\emergencystretch}{1em}
\maketitle
\setlength{\emergencystretch}{0pt}

\section{Introduction}
\label{sec:intro}

\begin{figure}[t]
  \centering
  % Figure 1: process sovereignty at a glance.
% Picture only: the figure environment, caption, and label live in 01_introduction.tex.
% Requires \usepackage{tikz} and \usetikzlibrary{arrows.meta}.
% House style shared with ShadowPath and Airplane Mode: Berlin Blue on white,
% neutral grey structure, one accent reserved for the untrusted channel.
\definecolor{ssblue}{HTML}{003B5C}%   Berlin Blue: wallet boundary and wallet flow
\definecolor{ssgray}{HTML}{5D6871}%   neutral lines, secondary text
\definecolor{ssaccent}{HTML}{C2410C}% single accent (vermilion): untrusted delivery
\resizebox{\columnwidth}{!}{%
\begin{tikzpicture}[
  x=1cm,y=1cm,
  font=\fontsize{8.4pt}{9.4pt}\selectfont,
  card/.style={draw=ssgray,rounded corners=2pt,line width=.7pt,fill=white,
    align=center,inner sep=2pt},
  pcard/.style={card,minimum width=3.35cm},
  wcard/.style={card,minimum width=4.15cm,minimum height=.86cm},
  region/.style={rounded corners=3pt,line width=.7pt},
  head/.style={font=\fontsize{9.5pt}{10pt}\selectfont\bfseries,inner sep=0pt},
  subhead/.style={font=\fontsize{7.6pt}{8pt}\selectfont,inner sep=0pt},
  arr/.style={-{Latex[length=1.9mm,width=1.45mm]},line width=1pt},
  normal/.style={arr,draw=ssgray},
  secure/.style={arr,draw=ssblue},
  untrusted/.style={arr,draw=ssaccent,dashed}
]
\def\ssub#1{{\fontsize{7.2pt}{8.6pt}\selectfont\color{ssgray}#1}}%
\def\xP{1.80}%   provider column
\def\xW{6.27}%   wallet column
\path[use as bounding box] (-0.15,0.25) rectangle (8.59,6.30);
%
% ---------- Regions ----------
\draw[region,draw=ssgray] (-.15,.25) rectangle (3.75,6.30);
\draw[region,draw=ssblue,line width=.9pt] (3.95,.25) rectangle (8.59,6.30);
%
% ---------- Service provider ----------
\node[head] at (1.8,5.95) {Service provider};
\node[subhead,text=ssgray] at (1.8,5.67) {controls process flow};
\node[pcard,minimum height=.88cm] (author) at (1.8,4.95)
  {\textbf{Process modeler}\\\ssub{BPMN business process}};
\node[pcard,minimum height=1.16cm] (package) at (1.8,3.65)
  {\textbf{Signed process}\\\textbf{package $P$}\\
   \ssub{states $\cdot$ actions $\cdot$ versions}};
\draw[normal] (author.south) -- (package.north);
\node[pcard,minimum height=1.82cm] (constraint) at (1.8,1.65)
  {\textbf{Design constraints}\\
   \ssub{no direct credential access}\\
   \ssub{fixed wallet capabilities}\\
   \ssub{native policy checks}\\
   \ssub{holder authorization}};
%
% ---------- Wallet ----------
\node[head,text=ssblue] at (6.27,6) {Wallet};
\node[subhead,text=ssblue] at (6.27,5.65) {controls privileged capabilities};
\node[wcard,draw=ssblue,minimum height=1.08cm] (plate) at (6.27,4.9)
  {\textbf{\color{ssblue}Wallet authority}\\
   \ssub{publisher grant $\cdot$ wallet policy}\\
   \ssub{holder authorization}};
\node[wcard] (gate) at (6.27,3.85)
  {\textbf{Validation gate}\\\ssub{signature $\cdot$ grant $\cdot$ types}};
\node[wcard] (runtime) at (6.27,2.75)
  {\textbf{Bounded runtime}\\\ssub{action $\leftrightarrow$ outcome}};
\node[wcard] (caps) at (6.27,1.65)
  {\textbf{Reviewed wallet capabilities}\\
   \ssub{present $\cdot$ issue $\cdot$ pay $\cdot$ device}};
\node[wcard,minimum height=.60cm] (vault) at (\xW,0.67)
  {\textbf{Credential and key store}};
\draw[secure] (gate.south) -- (runtime.north);
\draw[secure] (runtime.south) -- (caps.north);
\draw[secure] (caps.south) -- (vault.north);
%
% ---------- Untrusted delivery ----------
\draw[untrusted] (0.874,3.11) -- (0.88,2.85) -- (3.857,2.86) |- (4.22,3.7);
\node[draw=ssaccent,fill=white,rounded corners=1.5pt,line width=.6pt,
  inner xsep=2pt,inner ysep=1.5pt,align=center,text=ssaccent,
  font=\fontsize{6.8pt}{7.2pt}\selectfont\bfseries,anchor=center] (node1)
  at (2.35,2.8) {untrusted delivery};
\end{tikzpicture}%
}%
  \caption{Process sovereignty. The provider defines the operation order. The wallet validates the signed package and controls native execution.}
  \Description{A service provider authors a process and a registered publisher signs its package. Untrusted delivery connects the package to wallet validation. The design separates process flow from native capabilities, wallet policy, and holder authorization. The evaluated integration has native-binding and resume limitations.}
  \label{fig:architecture}
\end{figure}
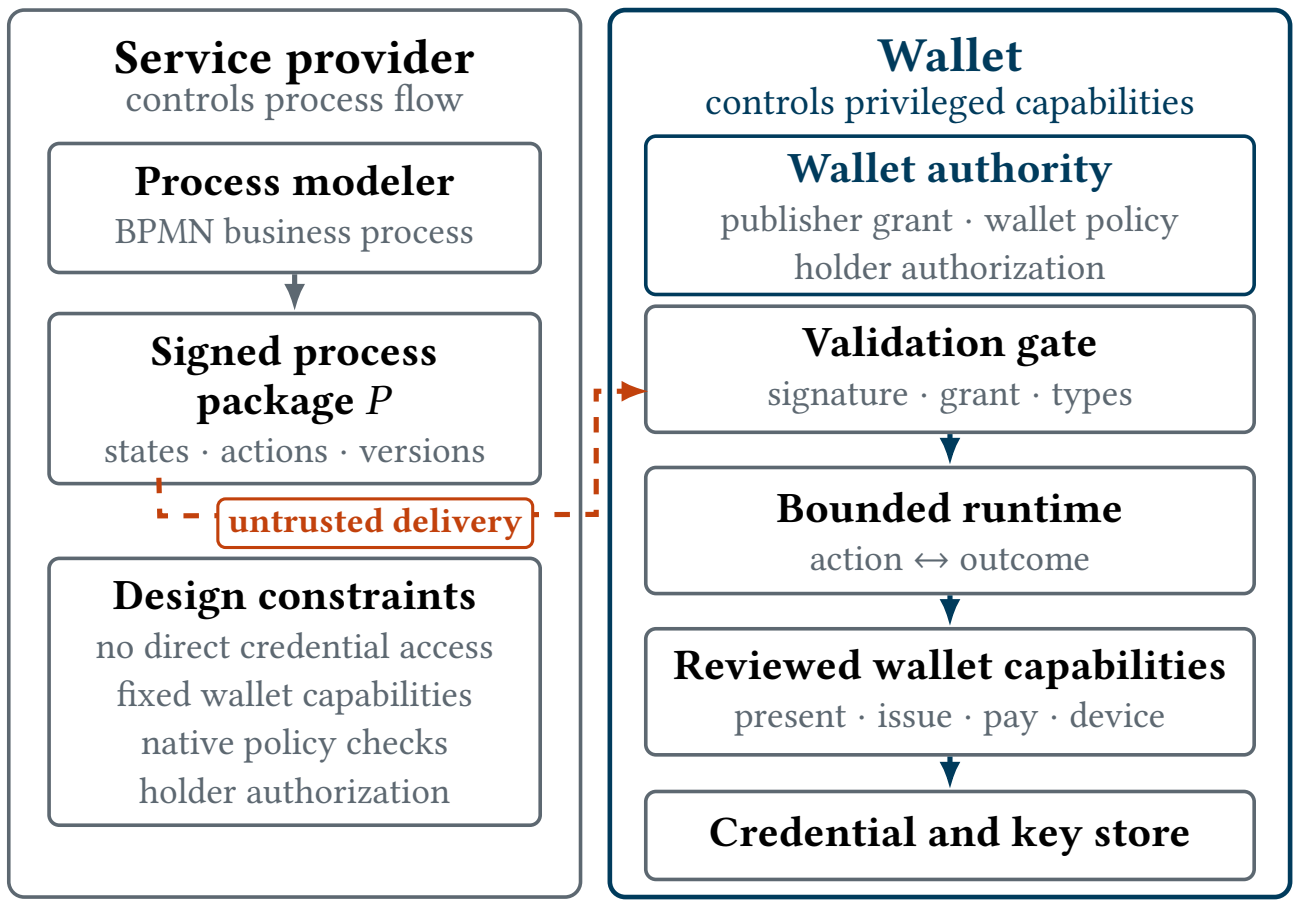

Digital services use mobile identity wallets to perform protected operations~\cite{10.1145/3341105.3374066,10.1145/3571509}. Mobile credentials can give guests access to smart locks~\cite{10.1145/3548606.3560590}. Our hotel check-in model combines reservation checking, identity presentation, payment, room-key issuance, and access activation. As a service provider, the hotel should be able to reorder these steps without waiting for a wallet update. The wallet must still enforce its own policy and obtain the holder’s authorization where required. We call this provider-defined flow of operations executed by the wallet a \emph{wallet-local process fragment}. The European Digital Identity (EUDI) Wallet framework assigns responsibilities for protected operations to wallet components~\cite{eidas2024,eudi_arf}.

Providers update wallet process fragments when service procedures change. A hotel may add city tax, reorder payment and identity presentation, or introduce a verification fallback. Embedding process logic in wallet software couples updates to wallet releases. A backend can instead choose each next step from the preceding outcome, requiring connectivity and reports of intermediate local outcomes. Such reporting can exceed the information the credential, payment, or access services themselves need. Local orchestration avoids these additional reports; necessary service exchanges remain. Mobile workflow engines~\cite{hackmann2006sliver,peng2014cloud} and server-driven interfaces~\cite{sharma2025freeflow} separate application logic from releases. Wallets need to restrict what downloaded logic may request from protected native operations. With \sysname, the hotel publishes a revised check-in procedure as a signed package, and the guest’s wallet runs it using only operations the hotel is granted.

Prior work treats identity wallets as security-sensitive components of identity and access management~\cite{9842532,DBLP:journals/bise/GlocklerSFF24}. The earlier \sysname prototype~\cite{sovereignsteps-artifact} accepted unsigned definitions, let verifier responses select target states, silently omitted unsupported revocation tasks, and lacked version control. In hotel check-in, an endpoint-selected state could skip payment and proceed to room-key issuance. Untrusted delivery could replace the process definition itself. We call the required separation \emph{process sovereignty}: providers control flow using wallet operations granted to their publisher, while the wallet controls package admission and privileged execution. Figure~\ref{fig:architecture} shows this design boundary. New privileged functionality requires a wallet update.

\sysname implements package and control-flow checks with signed, bounded process packages. A compiler translates a restricted Business Process Model and Notation (BPMN) profile into a package that references reviewed wallet capabilities. Before execution, the wallet checks the signature, publisher grant, lifecycle information, parameters, and graph. Native handlers validate protocol results and return outcomes that the runtime maps to permitted successors. External services cannot directly select a runtime state. Packages contain no executable code and cannot introduce wallet functionality. Full enforcement also depends on native handlers.

We study three research questions (RQ). \textbf{RQ1: Enforcement.} Does the wallet reject process behavior outside the permitted authority boundary? \textbf{RQ2: Process fit.} Do the two evaluated wallet process fragments fit the restricted model, and which paths depend on network access? \textbf{RQ3: Change locality and cost.} Which process changes remain within existing capability grants, and what is the wallet-side cost of the process layer?

We evaluate \sysname using hotel check-in and checkout, targeted negative tests, and synthetic scaling workloads. Both hotel fragments fit the package bounds. The validator rejected all \numAdv{} tested package mutations, and the compiler rejected all \numNeg{} unsupported models. Thirteen instances across seven change classes were admitted under the existing profile. Biometric matching required a new handler declaration and grant; the test did not execute biometrics. On an iPhone~13~Pro, processing a scripted outcome with package revalidation, transition, and persistence took a median of \walletDriverStepMs\,ms. Native binding of disclosed claims and destinations remains incomplete, and the distributed Swift driver lacks digest-bound resume. The evidence therefore supports selected admission and control-flow checks, not complete end-to-end confinement.

We contribute a wallet-specific authority model and a package and runtime design based on established signatures, grants, and finite-state execution. We identify which hotel-process updates fit the existing wallet profile and which enforcement duties remain with native handlers. An update can pass admission under the existing publisher grant yet change what the wallet can do offline. Moving remote credential presentation before the reservation check removed the only offline denial path.
\section{Background and Motivation}
\label{sec:background}

Credential protocols define exchanges among issuers, holders, and verifiers. An issuer issues a verifiable credential to a holder's wallet~\cite{w3cvc2025,oid4vci2025}, and the holder presents selected claims to a verifier~\cite{rfc9901,oid4vp2025}. The EUDI framework specifies wallet trust, relying-party registration, and proximity presentations~\cite{eudi_arf}. Credential specifications govern those exchanges rather than wallet business processes.

\subsection{Credential exchanges and business processes}

Hotel check-in distinguishes credential exchanges from business processes. Identity presentation may precede payment and room-key issuance. A successful presentation determines the outcome of the credential exchange, but not whether payment has completed or whether the process may proceed to room-key issuance. The business process must encode these dependencies and define how execution proceeds after success or failure.

BPMN distinguishes a participant's private process from collaborations and message choreographies among participants~\cite{bpmn2014}. The wallet-local fragment coordinates wallet-supported operations for one service, whereas issuers, payment services, and access-control systems retain control over their own processes.

\subsection{Process control and wallet authority}

Providers can update a wallet-local fragment without a wallet release when the requested operations are implemented, granted to the publisher, and admissible under the wallet's package checks. Adding a city-tax step or changing a fallback may reuse existing operations. A new credential protocol or device function requires new wallet functionality. An implemented operation outside the publisher's grant requires a grant change.

The provider encodes dependencies such as presentation before payment and payment before room-key issuance. Native handlers decide whether each requested operation is permitted and validate external responses before reporting an outcome. The runtime maps that outcome through the admitted process fragment. A verifier response cannot directly select room-key issuance or bypass an outstanding payment step. The provider's ordering authority therefore remains distinct from wallet policy and holder authorization.

\section{Requirements and Threat Model}
\label{sec:requirements}

The earlier prototype~\cite{sovereignsteps-artifact} exposed five failure modes in downloaded process execution: unauthenticated process replacement, endpoint-controlled state transitions, silent omission of process steps during compilation, compiler bypass, and missing lifecycle and execution controls. Together with the process-sovereignty boundary, these failures yield six requirements.

\subsection{Requirements}

We use \emph{capability} to refer to a reviewed wallet operation implemented by native wallet code, such as credential presentation, payment, or device control. Process changes reorder, parameterize, add, or remove invocations of capabilities that the wallet already supports. Capability changes introduce new wallet functionality.

\begin{description}[leftmargin=0pt,labelsep=3pt,topsep=2pt,itemsep=1pt,font=\normalfont\bfseries]
\item[R1 Authenticity.] The wallet accepts a process package only if its signature verifies under a registered publisher key and the process identifier belongs to that publisher's namespace. The delivery channel does not establish trust.
\item[R2 Bounded authority.] A package contains no executable code and selects only publisher-granted capabilities with typed literal parameters. The process graph is finite and acyclic, and only declared capability outcomes select successor states.
\item[R3 Change locality.] Changes using implemented capabilities in the publisher's grant require no wallet release if the package remains admissible under the existing schema and policy. An implemented capability outside the grant requires a grant change; new wallet functionality requires a wallet update.
\item[R4 Disclosure and endpoints.] Packages must declare requested presentation claims. Native handlers must bind actual disclosure to the signed claims and destinations to registered publisher origins (scheme, host, and port). Package admission alone is insufficient.
\item[R5 Lifecycle.] Every package has an expiry time and a version. The wallet maintains a minimum accepted version for each process and rejects expired packages and versions below this floor.
\item[R6 Explicit offline behavior.] Every network operation defines an offline outcome. The package structure exposes before execution which start-to-terminal paths depend on network access.
\end{description}

\subsection{Actors and trust boundary}

The \emph{provider} defines the service procedure, and a \emph{process modeler} authors its wallet-local fragment. A registered \emph{publisher} compiles, signs, and distributes the process package. An untrusted \emph{delivery channel}, such as a hotel kiosk, QR code, or catalog, transports it. The \emph{wallet} validates the package and controls execution; the \emph{holder} authorizes protected operations where required. External \emph{endpoints}, including issuers, verifiers, and payment services, return protocol results to native wallet handlers.

The trusted computing base comprises the wallet software, cryptographic functions, credential store, publisher registry, validator, runtime, and native capability handlers. Lifecycle enforcement requires a reliable clock and intact persisted version floors. Native handlers enforce wallet policy and holder authorization, including consent where required, for protected operations.

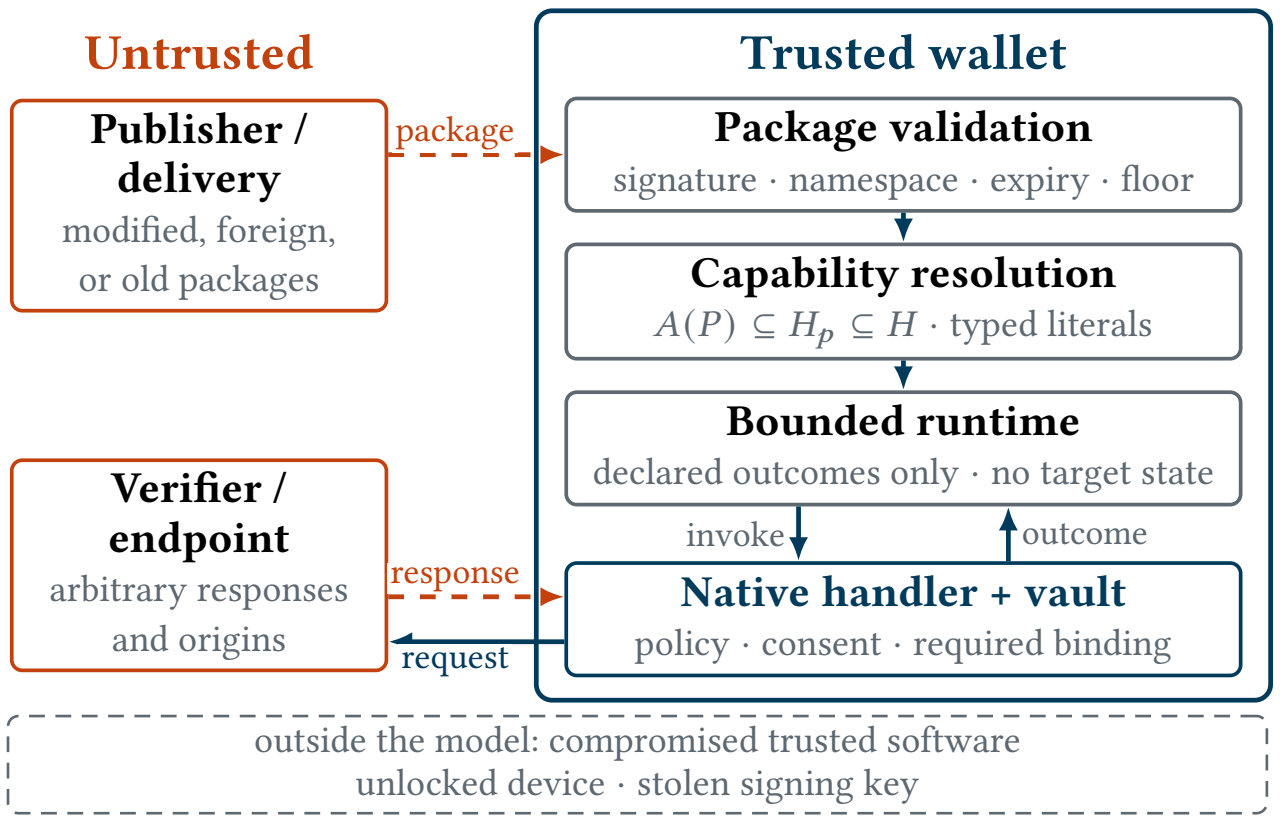
\begin{figure}[t]
\centering
% Figure 2: threat model and enforcement chain, designed for one ACM column.
% Picture only: the figure environment, caption, and label live in 03_requirements.tex.
% Requires \usepackage{tikz} and \usetikzlibrary{arrows.meta,calc}.
% House style shared with Figure 1, ShadowPath, and Airplane Mode: Berlin Blue
% on white, neutral grey structure, one accent reserved for untrusted input.
% Every line break is explicit, so nothing wraps or hyphenates.
\definecolor{tmblue}{HTML}{003B5C}%   Berlin Blue: trusted wallet and its flow
\definecolor{tmgray}{HTML}{5D6871}%   neutral lines, secondary text
\definecolor{tmaccent}{HTML}{C2410C}% single accent (vermilion): untrusted sources and input
\resizebox{\columnwidth}{!}{%
\begin{tikzpicture}[
  x=1cm,y=1cm,
  font=\fontsize{8.4pt}{9.4pt}\selectfont,
  card/.style={rounded corners=2pt,line width=.7pt,fill=white,
    align=center,inner sep=2pt},
  attacker/.style={card,draw=tmaccent,minimum width=25mm,minimum height=13mm},
  gate/.style={card,draw=tmgray,minimum width=45mm,minimum height=7.5mm},
  head/.style={font=\fontsize{9.5pt}{10pt}\selectfont\bfseries,inner sep=0pt},
  arr/.style={-{Latex[length=1.6mm,width=1.3mm]},line width=.9pt},
  attack/.style={arr,draw=tmaccent,dashed},
  flow/.style={arr,draw=tmblue},
  edgeLabel/.style={font=\fontsize{6.8pt}{7.2pt}\selectfont,
    fill=white,inner sep=.6pt}
]
\def\tmsub#1{{\fontsize{7.2pt}{8.6pt}\selectfont\color{tmgray}#1}}%
\path[use as bounding box] (-0.05,-0.15) rectangle (8.50,5.25);
%
% ---------- Trusted wallet: frame and four ordered enforcement points ----------
\draw[tmblue,rounded corners=3pt,line width=.9pt] (3.55,0.60) rectangle (8.45,5.20);
\node[head,text=tmblue] at (6.00,4.93) {Trusted wallet};
\node[gate] (validation) at (6.00,4.24)
  {\textbf{Package validation}\\
   \tmsub{signature $\cdot$ namespace $\cdot$ expiry $\cdot$ floor}};
\node[gate] (resolver) at (6.00,3.26)
  {\textbf{Capability resolution}\\
   \tmsub{$A(P)\subseteq H_p\subseteq H$ $\cdot$ typed literals}};
\node[gate] (runtime) at (6.00,2.28)
  {\textbf{Bounded runtime}\\
   \tmsub{declared outcomes only $\cdot$ no target state}};
\node[gate,draw=tmblue] (native) at (6.00,1.14)
  {\textbf{\color{tmblue}Native handler + vault}\\
   \tmsub{policy $\cdot$ consent $\cdot$ required binding}};
\draw[flow] (validation) -- (resolver);
\draw[flow] (resolver) -- (runtime);
\draw[flow] ([xshift=-7mm]runtime.south) --
  node[left=1.5pt,edgeLabel,fill=none,text=tmgray] {invoke}
  ([xshift=-7mm]native.north);
\draw[flow] ([xshift=7mm]native.north) --
  node[right=1.5pt,edgeLabel,fill=none,text=tmgray] {outcome}
  ([xshift=7mm]runtime.south);
%
% ---------- Untrusted sources ----------
\node[head,text=tmaccent] at (1.30,4.93) {Untrusted};
% faces Package validation
\node[attacker] (publisher) at (1.30,3.90)
  {\textbf{Publisher /}\\\textbf{delivery}\\
   \tmsub{modified, foreign,}\\\tmsub{or old packages}};
% faces Native handler + vault
\node[attacker] (verifier) at (1.30,1.50)
  {\textbf{Verifier /}\\\textbf{endpoint}\\
   \tmsub{arbitrary responses}\\\tmsub{and origins}};
%
% ---------- Each untrusted input meets an explicit enforcement point ----------
\draw[attack] (publisher.east |- validation.west) --
  node[above,pos=.38,edgeLabel,text=tmaccent] {package} (validation.west);
\draw[attack] (verifier.east |- {$(native.west)+(0,.15)$}) --
  node[above,pos=.38,edgeLabel,text=tmaccent] {response} ($(native.west)+(0,.15)$);
\draw[flow] ($(native.west)+(0,-.15)$) --
  node[below,pos=.62,edgeLabel,text=tmblue] {request}
  (verifier.east |- {$(native.west)+(0,-.15)$});
%
% ---------- Explicit boundary of the security argument ----------
\node[draw=tmgray,densely dashed,rounded corners=2pt,line width=.5pt,
  font=\fontsize{7.2pt}{8.2pt}\selectfont,text=tmgray,
  align=center,minimum width=84mm,inner sep=1.8pt]
  at (4.225,.17)
  {outside the model: compromised trusted software\\
   unlocked device $\cdot$ stolen signing key};
\end{tikzpicture}%
}%
\caption{Threat model and required checks. Endpoints respond to native handlers, which return validated outcomes to the runtime. Native binding remains incomplete (Section~\ref{sec:evaluation}). Compromised trusted software, unlocked-device control, and stolen signing keys are excluded.}
\Description{A publisher or untrusted delivery channel sends modified, foreign, or old process packages to the trusted wallet. Package validation checks signatures, namespaces, expiry, and version floors. Capability resolution checks publisher grants and typed parameters. The runtime invokes native handlers and accepts their validated outcomes rather than endpoint-selected states. Native handlers send protocol requests to endpoints and validate their responses. Native handlers must apply wallet policy and holder authorization and bind protocol-selected claims and destinations to the signed package. The evaluation reports incomplete integration of this binding. Compromised trusted software, physical control of an unlocked device, and stolen signing keys are outside the model.}
\label{fig:threat-model}
\end{figure}

\subsection{Adversary}

The EUDI Wallet risk register identifies message replay and response manipulation as threats. We examine both in hotel check-in, where an attacker may control package delivery or an external endpoint~\cite{eu2024walletcertification}. A delivery adversary may observe, replay, delay, drop, or modify packages and messages. The delivery adversary may replay an old signed package or submit a package under an arbitrary publisher identity. An endpoint may return arbitrary response data. The wallet must block process replacement, endpoint-selected runtime states, and capabilities outside the publisher's grant.

An authorized publisher is trusted for its signing identity, but not for unrestricted wallet access. The publisher may construct any package allowed by the process language and may request more claims than a service requires. The wallet must still limit the package to the publisher's granted capabilities and registered origins. \sysname does not determine whether a requested claim is semantically necessary; wallet policy and holder authorization decide whether the corresponding presentation proceeds.

Compromise of trusted wallet components, physical control of an unlocked device, and theft of a publisher signing key are outside the threat model (Figure~\ref{fig:threat-model}).
\section{\sysname Design}
\label{sec:design}

\sysname separates compilation, admission, and execution. The publisher compiles the provider\textquotesingle{}s flow into a signed package. Independent wallet validation checks its authenticity, grants, lifecycle, and structure. The runtime then invokes native handlers and maps their outcomes to permitted successors.

\subsection{Signed packages represent wallet-local process fragments}

A process package represents one wallet-local process fragment as
\[
P = (id, v, v_{floor}, t_{exp}, S, s_0, a, T, \sigma).
\]
The identifier $id$ names a process family in the publisher's namespace. The version $v \geq 1$ identifies the package version. The asserted floor $1 \leq v_{floor} \leq v$ allows an update to retire older versions (Section~\ref{sec:runtime}), and $t_{exp}$ defines the expiry time. The finite set $S$ is the disjoint union of action states $S_A$ and terminal states labeled \emph{success}, \emph{deny}, or \emph{error}. The initial state $s_0$ belongs to $S_A$. The function $a$ assigns one typed wallet operation with literal parameters to each action state. Let $O$ denote the finite union of the registered handlers' outcome sets; the partial function $T: S_A \times O \rightharpoonup S$ maps an outcome to the next state.

The publisher encodes all package fields except $\sigma$ as the payload of a compact JSON Web Signature (JWS)~\cite{rfc7515}. Ed25519~\cite{rfc8032} signs the standard JWS signing input, covering the protected header and encoded payload. The wallet authenticates the package under its namespace's registered publisher key, regardless of delivery.

\subsection{Publisher grants restrict wallet operations}

The wallet defines a reviewed vocabulary $H$ of operations that process packages may request. Each operation resolves to a native handler with a parameter schema, a finite outcome set, and a locality label (Table~\ref{tab:registry}). The reference profile contains local operations, network operations, and \act{PRESENT\_\allowbreak CREDENTIAL}, whose locality depends on the presentation channel.

\begin{table}[t]
\centering
\caption{Wallet handlers and publisher grants.}
\label{tab:registry}
\footnotesize
\begin{tabular}{@{}p{.46\columnwidth}@{}p{.15\columnwidth}@{}p{.20\columnwidth}@{}p{.19\columnwidth}@{}}
\toprule
Handler & Locality & Outcomes & Grants \\
\midrule
\texttt{VERIFY\_LOCAL\_CREDENTIAL} & L & s, f & H, T, U \\
\multicolumn{4}{@{\hspace{0.6em}}>{\raggedright\arraybackslash}p{\dimexpr\columnwidth-.6em\relax}@{}}{\mbox{\texttt{cacheOnly}$^{*}$: enum}; \mbox{\texttt{credentialType}: string}} \\
\addlinespace[2pt]
\texttt{REQUEST\_USER\_INPUT} & L & s, f & H, U \\
\multicolumn{4}{@{\hspace{0.6em}}>{\raggedright\arraybackslash}p{\dimexpr\columnwidth-.6em\relax}@{}}{\mbox{\texttt{formType}: enum}; \mbox{\texttt{promptMessage}: string}} \\
\addlinespace[2pt]
\texttt{USER\_NOTIFICATION} & L & s & H, T, U \\
\multicolumn{4}{@{\hspace{0.6em}}>{\raggedright\arraybackslash}p{\dimexpr\columnwidth-.6em\relax}@{}}{\mbox{\texttt{alertType}$^{*}$: enum}; \mbox{\texttt{message}: string}} \\
\addlinespace[2pt]
\texttt{LOG\_EVENT} & L & s & H, T, U \\
\multicolumn{4}{@{\hspace{0.6em}}>{\raggedright\arraybackslash}p{\dimexpr\columnwidth-.6em\relax}@{}}{\mbox{\texttt{eventMessage}: string}; \mbox{\texttt{status}$^{*}$: enum}} \\
\addlinespace[2pt]
\texttt{ACTIVATE\_REMOTE\_CONTROL} & L & s, f & H \\
\multicolumn{4}{@{\hspace{0.6em}}>{\raggedright\arraybackslash}p{\dimexpr\columnwidth-.6em\relax}@{}}{\mbox{\texttt{permissions}: list}; \mbox{\texttt{roomId}$^{*}$: string}} \\
\addlinespace[2pt]
\texttt{MANAGE\_CREDENTIAL} & L & s, f & H \\
\multicolumn{4}{@{\hspace{0.6em}}>{\raggedright\arraybackslash}p{\dimexpr\columnwidth-.6em\relax}@{}}{\mbox{\texttt{action}: enum}; \mbox{\texttt{credentialType}: string}} \\
\addlinespace[2pt]
\texttt{PRESENT\_CREDENTIAL} & L/N & s, f, o & H, T, U \\
\multicolumn{4}{@{\hspace{0.6em}}>{\raggedright\arraybackslash}p{\dimexpr\columnwidth-.6em\relax}@{}}{\mbox{\texttt{channel}: enum}; \mbox{\texttt{claims}: list, disclosure}; \mbox{\texttt{endpointUrl}$^{\dagger}$: endpoint}; \mbox{\texttt{presentationRequest}: list}; \mbox{\texttt{targetDevice}$^{\dagger}$: enum}} \\
\addlinespace[2pt]
\texttt{REQUEST\_VC} & N & s, f, o & H, T \\
\multicolumn{4}{@{\hspace{0.6em}}>{\raggedright\arraybackslash}p{\dimexpr\columnwidth-.6em\relax}@{}}{\mbox{\texttt{credentialEndpointUrl}: endpoint}; \mbox{\texttt{credentialType}: string}; \mbox{\texttt{issuerId}$^{*}$: string}} \\
\addlinespace[2pt]
\texttt{PROCESS\_PAYMENT} & N & s, f, o & H \\
\multicolumn{4}{@{\hspace{0.6em}}>{\raggedright\arraybackslash}p{\dimexpr\columnwidth-.6em\relax}@{}}{\mbox{\texttt{amount}: decimal string}; \mbox{\texttt{currency}: enum}; \mbox{\texttt{merchantId}: string}; \mbox{\texttt{paymentEndpointUrl}: endpoint}} \\
\addlinespace[2pt]
\texttt{REVOKE\_CREDENTIAL} & N & s, f, o & -- \\
\multicolumn{4}{@{\hspace{0.6em}}>{\raggedright\arraybackslash}p{\dimexpr\columnwidth-.6em\relax}@{}}{\mbox{\texttt{credentialType}: string}; \mbox{\texttt{endpointUrl}: endpoint}} \\
\bottomrule
\end{tabular}
\par\smallskip
\begin{minipage}{\columnwidth}\raggedright
Indented lines list typed parameters. L/N = local/network. s/f/o = success/failure/offline. H/T/U = hotel/transit/university. \mbox{$^{*}$ Optional field.} \mbox{$^{\dagger}$ Field specific to a channel.}
\par Admission checks registered endpoint origins and non-empty disclosure lists. Native binding of claims and destinations remains incomplete.
\end{minipage}
\end{table}

The registry binds publisher $p$ to its signing keys, namespace, network origins, and grant $H_p$. Let $A(P)$ denote the operation types in package $P$. During admission, the wallet checks $A(P) \subseteq H_p \subseteq H$. The transit grant excludes hotel payments and remote control even if the wallet supports both. Reordering, parameterizing, adding, or removing granted invocations requires a newly signed package. An operation in $H \setminus H_p$ needs a grant change. One outside $H$ needs a wallet update. A new endpoint origin needs a registry update even for a granted operation.

Packages contain only typed literal parameters. They cannot execute expressions, inspect runtime context, access credentials or keys, or load another process. Native handlers enforce wallet policy and holder authorization, including consent where required. Packages select permitted operations but cannot bypass their handlers.

\subsection{The compiler rejects unsupported BPMN}
\label{sec:compiler}

The compiler accepts a restricted BPMN profile that maps directly to the package model. The profile contains one start event, tasks mapped to wallet operations, exclusive outcome gateways, merges, and result-labeled end events. Unsupported behavior causes compilation to fail rather than approximate or remove it.

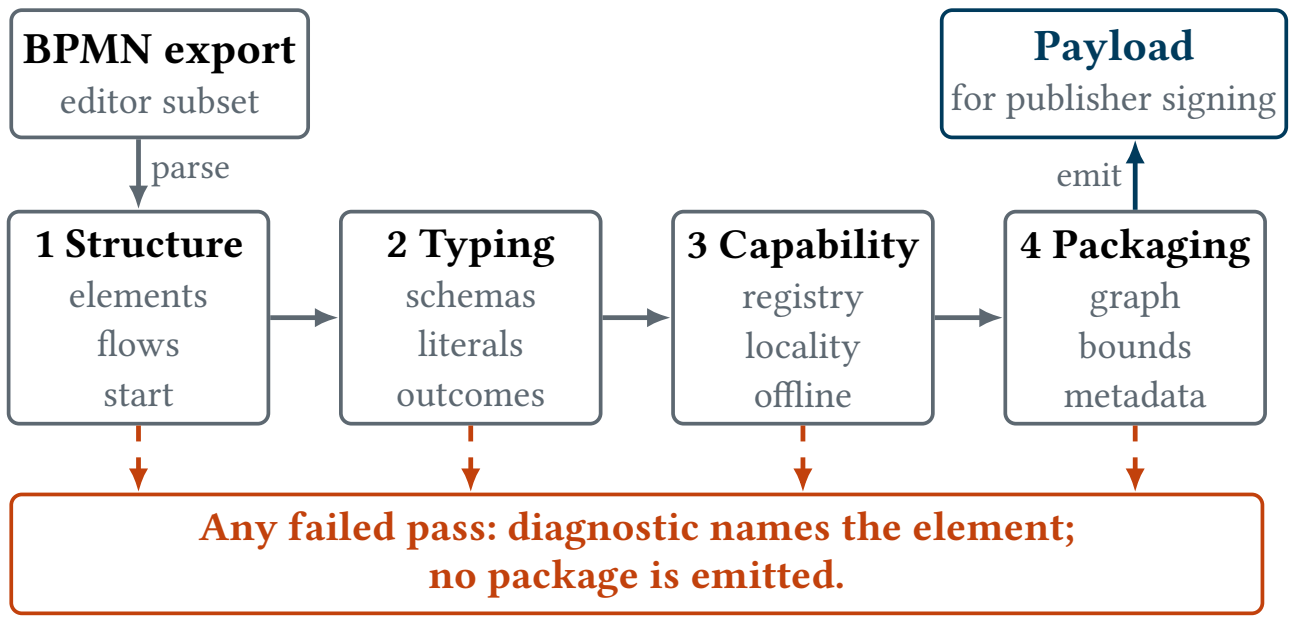
\begin{figure}[t]
\centering
% Figure: compiler contract and fail-closed boundary, one ACM column.
% Picture only: the figure environment, caption, and label live in 04_design.tex.
% Requires \usepackage{tikz} and \usetikzlibrary{arrows.meta}.
% House style shared with Figures 1 and 2, ShadowPath, and Airplane Mode:
% Berlin Blue on white, neutral grey structure, one accent reserved for rejection.
% Every line break is explicit, so nothing wraps or hyphenates.
%
% Layout (U shape): BPMN export drops into pass 1, the four passes run
% left to right, pass 4 emits up into the payload, and every pass has
% its own straight fail arrow into the shared reject bar.
\definecolor{ccblue}{HTML}{003B5C}%   Berlin Blue: emitted payload
\definecolor{ccgray}{HTML}{5D6871}%   neutral lines, secondary text
\definecolor{ccaccent}{HTML}{C2410C}% single accent (vermilion): failed pass, no package
\resizebox{\columnwidth}{!}{%
\begin{tikzpicture}[
  x=1pt,y=1pt,
  font=\fontsize{8.4pt}{9.4pt}\selectfont,
  box/.style={rounded corners=2pt,line width=.7pt,fill=white,align=center,
    inner xsep=1.8pt,inner ysep=2.5pt},
  source/.style={box,draw=ccgray,minimum width=56pt,minimum height=24pt},
  output/.style={box,draw=ccblue,minimum width=56pt,minimum height=24pt},
  pass/.style={box,draw=ccgray,inner xsep=1pt,minimum width=49pt,minimum height=40pt,
    font=\fontsize{8pt}{9.4pt}\selectfont},
  reject/.style={box,draw=ccaccent,text=ccaccent,minimum width=236pt,inner ysep=3pt,
    font=\fontsize{7.8pt}{9pt}\selectfont\bfseries},
  arr/.style={-{Latex[length=1.6mm,width=1.3mm]},line width=.9pt},
  arrow/.style={arr,draw=ccgray},
  emit/.style={arr,draw=ccblue},
  fail/.style={arr,draw=ccaccent,dashed},
  tiny/.style={font=\fontsize{6.8pt}{7.2pt}\selectfont,text=ccgray,inner sep=2pt}
]
\def\ccsub#1{{\fontsize{7.2pt}{8.6pt}\selectfont\color{ccgray}#1}}%
% No fixed canvas: the picture is trimmed to its content (~237 pt wide),
% so \resizebox scales by only ~1.02.
%
% ---------- Four passes (centres 24 / 86.7 / 149.3 / 212 pt) ----------
\node[pass] (structure) at (24,0)
  {\textbf{1 Structure}\\\ccsub{elements}\\\ccsub{flows}\\\ccsub{start}};
\node[pass] (typing) at (86.67,0)
  {\textbf{2 Typing}\\\ccsub{schemas}\\\ccsub{literals}\\\ccsub{outcomes}};
\node[pass] (capability) at (149.33,0)
  {\textbf{3 Capability}\\\ccsub{registry}\\\ccsub{locality}\\\ccsub{offline}};
\node[pass] (packaging) at (212,0)
  {\textbf{4 Packaging}\\\ccsub{graph}\\\ccsub{bounds}\\\ccsub{metadata}};
\draw[arrow] (structure) -- (typing);
\draw[arrow] (typing) -- (capability);
\draw[arrow] (capability) -- (packaging);
%
% ---------- Input (top left) and output (top right) ----------
\node[source] (input) at (28,46)
  {\textbf{BPMN export}\\\ccsub{editor subset}};
\node[output] (signed) at (208,46)
  {\textbf{\color{ccblue}Payload}\\\ccsub{for publisher signing}};
\draw[arrow] (input.south -| structure) --
  node[right,tiny] {parse} (structure.north);
\draw[emit] (packaging.north) --
  node[left,tiny] {emit} (signed.south -| packaging);
%
% ---------- Fail-closed boundary: one straight arrow per pass ----------
\node[reject,anchor=north] (reject) at (118,-33)
  {Any failed pass: diagnostic names the element;\\
   no package is emitted.};
\foreach \p in {structure,typing,capability,packaging}
  \draw[fail] (\p.south) -- (\p.south |- reject.north);
\end{tikzpicture}%
}%
\caption{Compiler pipeline. Four passes either produce a payload for signing or reject the BPMN model and identify the offending element.}
\Description{A left-to-right compiler pipeline starts with a BPMN editor export and checks structure, typing, capabilities, and packaging before producing a payload for publisher signing. A failed pass produces a diagnostic and no package.}
\label{fig:compiler}
\end{figure}

The compiler performs four passes (Figure~\ref{fig:compiler}). The \emph{structure} pass rejects scripts, call activities, unsupported gateways, loops, subprocesses, asynchronous events, and malformed control flow. The \emph{typing} pass binds operation schemas, converts parameters to typed literals, rejects expressions, and checks declared outcomes. The \emph{capability} pass checks operation availability, locality, and explicit offline branches for network operations. The \emph{packaging} pass assigns metadata, rejects unreachable states and cycles, orders the states deterministically, and emits the payload for signing.

For branching, an exclusive gateway directly follows one task and tests its returned outcome. Duplicate or undeclared outcome branches are rejected. A default branch covers remaining declared outcomes. Single-exit merges resolve to their next task or end event. Without branching, the reference profile maps success to the successor. Other unmapped outcomes fail closed at runtime, but network actions must map offline. A failed pass identifies the offending element and emits no package. The rules define the supported translation; wallet admission independently checks its output.

The restricted profile excludes long waits and asynchronous events. Long-running business processes are therefore represented as separate bounded fragments (Section~\ref{sec:stations}).

\subsection{The wallet validates every package before execution}

Compilation does not establish trust because the publisher controls the submitted package. The wallet independently validates its authenticity and whether it is authorized for that publisher.

The reference profile limits a compact JWS to $16{,}384$ bytes and a process package to $S_{\max}=64$ states. The configurable bounds limit package size and action invocations per uninterrupted traversal; Section~\ref{sec:evaluation} separately evaluates validation beyond these operational bounds. The validator first checks package size, JWS structure, registered publisher key, and signature. Strict JSON parsing precedes checks of the package schema, publisher namespace, expiry, version floor, and state count. Graph checks require a valid initial state, existing transition targets, complete reachability, and no cycles.

The validator checks every action state against the publisher grant $H_p$. Action checks cover the operation type, parameter types, declared outcomes, and required offline transition. Credential presentations require a non-empty claim set. Network operations require an \code{https} origin registered to the publisher, defined by scheme, host, and port. Admission constrains package literals. Native handlers must bind protocol-selected claims and destinations to the signed package (Section~\ref{sec:analysis}).

Strict parsing rejects duplicate keys, floating-point values, and trailing data. Otherwise, different parsers could interpret the same signed bytes differently, e.g., by selecting different values for a duplicated state identifier. The wallet accepts a package only after all validation checks succeed.

\subsection{Handler outcomes determine the next step}
\label{sec:runtime}

The runtime maintains state $s$. For an action state, it resolves $a(s)$ through the fixed handler registry and invokes the native handler. The handler returns outcome $o$, and the runtime advances through $T(s,o)$. An undeclared outcome or missing transition terminates the run in a fail-closed error state.

External endpoints return results, not runtime states. Native handlers validate protocol-specific results and map them to declared outcomes. A verifier can trigger success or failure only through a handler's validation logic. The logic cannot select payment, room-key issuance, or another runtime state. The package defines the successor for each outcome mapped at the current state.

Acyclicity bounds an uninterrupted traversal to at most $|S_A|$ action invocations; it does not bound handler latency or establish business-rule correctness. Resuming an interrupted action may repeat its external effect. Exact-definition resume requires persisting the package identifier, version, signed-payload digest, and state, then comparing the digest after revalidation. The Python reference implements this check. The distributed Swift driver pins the identifier and version but lacks the digest comparison (Section~\ref{sec:implementation}). Neither implementation establishes exactly-once external effects.

Lifecycle checks prevent rollback below the stored version floor. For each process identifier, the wallet stores a local floor $floor[id]$. Installing a package updates
\[
floor[id] \leftarrow \max(floor[id], v_{floor}).
\]
The wallet rejects $v < floor[id]$. A compatible update leaves $v_{floor}$ unchanged, allowing existing runs to finish before expiry. A forced update sets $v_{floor}=v$ to retire older versions. At every start or re-entry after a handler outcome, expiry or a version below the stored floor terminates the run.

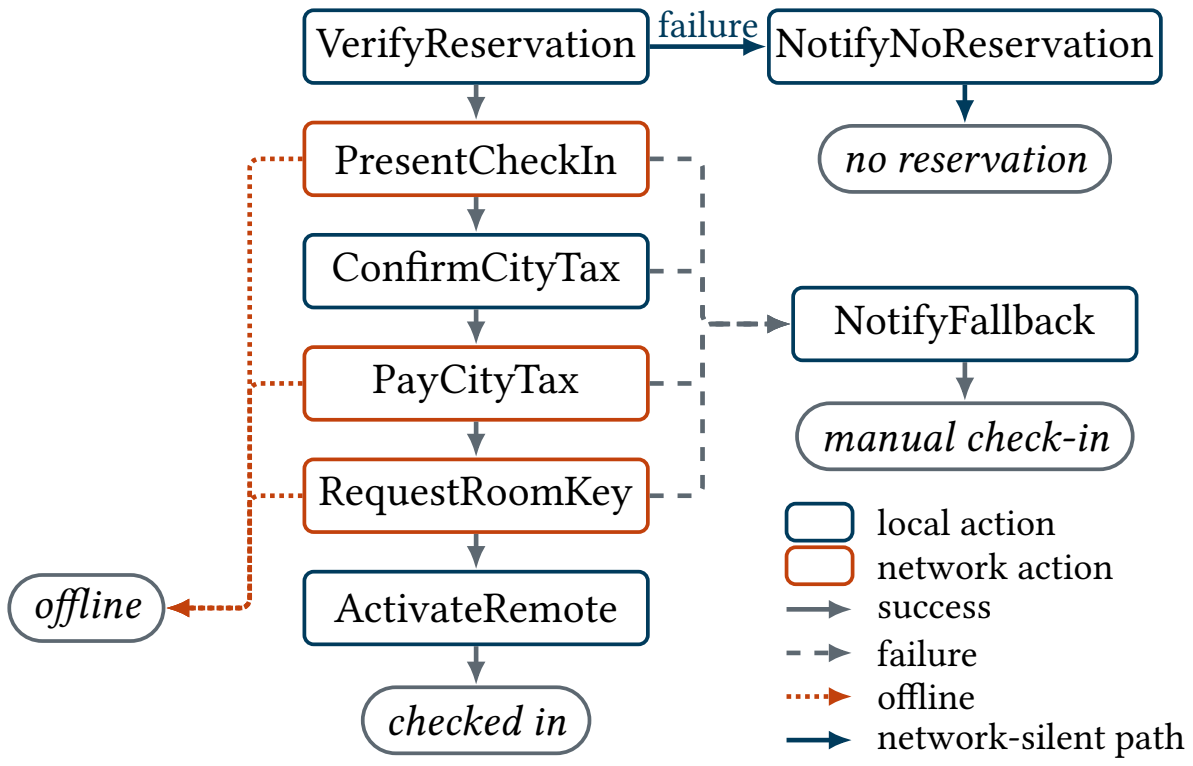
\begin{figure}[t]
\centering
% Figure: the compiled hotel check-in package (12 states, 16 transitions), column width.
% Picture only: the figure environment, caption, and label live in 04_design.tex.
% Requires \usepackage{tikz} and \usetikzlibrary{arrows.meta}.
% House style shared with the other figures, ShadowPath, and Airplane Mode:
% Berlin Blue on white, neutral grey structure, one accent reserved for the network.
% Blue = local (wallet-only), accent = network; edge kinds also differ by dash
% pattern, so the graph stays readable in greyscale.
\definecolor{ciblue}{HTML}{003B5C}%   Berlin Blue: local actions, network-silent path
\definecolor{cigray}{HTML}{5D6871}%   neutral lines, terminals, secondary text
\definecolor{ciaccent}{HTML}{C2410C}% single accent (vermilion): network actions, offline
\begingroup
\resizebox{\columnwidth}{!}{%
\begin{tikzpicture}[
  x=1cm,y=1cm,
  font=\fontsize{9.4pt}{10.4pt}\selectfont,
  st_local/.style={rounded corners=2pt,draw=ciblue,line width=.8pt,fill=white,
    minimum width=2.6cm,minimum height=.55cm,inner sep=1.5pt},
  st_net/.style={st_local,draw=ciaccent},
  term/.style={rounded corners=2.5mm,draw=cigray,line width=.8pt,fill=white,
    minimum height=.5cm,inner xsep=5pt,inner ysep=2pt,
    font=\fontsize{9.4pt}{10.4pt}\selectfont\itshape},
  arr/.style={-{Latex[length=1.8mm,width=1.45mm]},line width=1pt,rounded corners=2pt},
  e_ok/.style={arr,draw=cigray},
  e_fail/.style={arr,draw=cigray,dashed},
  e_off/.style={arr,draw=ciaccent,densely dotted},
  e_priv/.style={arr,draw=ciblue},
  lab/.style={font=\fontsize{8.2pt}{9pt}\selectfont,inner xsep=1.4pt,inner ysep=1.5pt},
  leg/.style={anchor=west,inner sep=0pt,font=\fontsize{8.2pt}{9pt}\selectfont}
]
% Tight crop around actual content
\path[use as bounding box] (-3.75,-5.40) rectangle (5.95,0.32);
%
% ---------- Success path ----------
\node[st_local] (verify)   at (0,0)     {VerifyReservation};
\node[st_net]   (present)  at (0,-0.85) {PresentCheckIn};
\node[st_local] (confirm)  at (0,-1.70) {ConfirmCityTax};
\node[st_net]   (pay)      at (0,-2.55) {PayCityTax};
\node[st_net]   (key)      at (0,-3.40) {RequestRoomKey};
\node[st_local] (activate) at (0,-4.25) {ActivateRemote};
\node[term]     (ok)       at (0,-5.10) {checked in};
\foreach \a/\b in {verify/present,present/confirm,confirm/pay,pay/key,
  key/activate,activate/ok}{
  \draw[e_ok] (\a.south) -- (\b.north);
}
%
% ---------- Early network-silent denial ----------
\node[st_local,minimum width=2.9cm] (noresv) at (3.7,0) {NotifyNoReservation};
\node[term] (endnores) at (3.7,-0.85) {no reservation};
\draw[e_priv] (verify.east) -- node[lab,above,text=ciblue] {failure} (noresv.west);
\draw[e_priv] (noresv.south) -- (endnores.north);
%
% ---------- Failure branches ----------
\node[st_local] (fallback) at (3.7,-2.10) {NotifyFallback};
\node[term] (endfall) at (3.7,-2.95) {manual check-in};
\draw[e_ok] (fallback.south) -- (endfall.north);
\foreach \s in {present,confirm,pay,key}{
  \draw[e_fail] (\s.east) -- ++(0.40,0) |- (fallback.west);
}
%
% ---------- Offline branches ----------
\node[term] (offline) at (-2.95,-4.25) {offline};
\foreach \s in {present,pay,key}{
  \draw[e_off] (\s.west) -- ++(-0.40,0) |- (offline.east);
}
%
% ---------- Legend ----------
\begin{scope}[shift={(2.35,-3.60)}]
\node[st_local,minimum width=.5cm,minimum height=.28cm] at (.25,0) {};
\node[leg] at (.68,0) {local action};
\node[st_net,minimum width=.5cm,minimum height=.28cm] at (.25,-.33) {};
\node[leg] at (.68,-.33) {network action};
\draw[e_ok] (0,-.66) -- (.5,-.66);
\node[leg] at (.68,-.66) {success};
\draw[e_fail] (0,-.99) -- (.5,-.99);
\node[leg] at (.68,-.99) {failure};
\draw[e_off] (0,-1.32) -- (.5,-1.32);
\node[leg] at (.68,-1.32) {offline};
\draw[e_priv] (0,-1.65) -- (.5,-1.65);
\node[leg] at (.68,-1.65) {network-silent path};
\end{scope}
\end{tikzpicture}%
}%
\endgroup
\caption{Hotel check-in graph. Blue/orange marks local/network classification. One of nine explicit paths denies before any network dispatch. Unmapped outcomes fail closed outside the graph.}
\Description{A vertical sequence of wallet operations runs from reservation verification to remote-room activation. Presentation, payment, and room-key request operations contact remote services. Failure and offline outcomes lead to separate terminal paths. A local no-reservation path terminates after package acquisition without contacting a remote service.}
\label{fig:checkin}
\end{figure}

\subsection{Package structure exposes offline paths}
\label{sec:offline}

A start-to-terminal path $\pi$ is \emph{network-free} when it contains no operation classified as requiring a remote service. Execution additionally requires the package, credentials, and any policy-required status data to be available locally. A proximity presentation counts as local only when its handler needs no remote service; it may still disclose claims to a co-located verifier. Let $N(\pi)$ denote the network operations on this path.

The analysis counts handler dispatches in $N(\pi)$, not packets or protocol messages. Its network-free classification assumes that native handlers respect their locality labels. A failure path is \emph{network-silent} when it terminates before any network-labeled dispatch after package acquisition. Figure~\ref{fig:checkin} shows the local early-denial path. The graph exposes declared network dependencies before execution; it does not establish successful offline service completion.

\subsection{Credential lifecycle state remains outside the process package}
\label{sec:stations}

Credential validity and revocation status persist between bounded fragments such as hotel check-in and checkout. Packages may request issuance, presentation, or local archival. Issuers maintain validity and revocation status; verifiers check status during presentation, for example via Bitstring Status List~\cite{bitstring2025}.

Local archival changes only wallet storage. Neither archival nor fragment completion or interruption changes issuer-maintained status. Packages contain no status endpoints. Credential handlers perform status checks independently.
\section{Security and Privacy Analysis}
\label{sec:analysis}

We analyze R1--R6 under the threat model in Section~\ref{sec:requirements}. The arguments assume correct trusted wallet components, authentic publisher keys, and, where required, a reliable clock and intact persisted state. Section~\ref{sec:evaluation} empirically tests selected boundary violations; these tests establish neither parser safety nor handler correctness.

\paragraph{R1: Package authenticity is independent of delivery.} The wallet accepts a package only if its signature verifies under a registered publisher key and its identifier belongs to that publisher's namespace. Assuming Ed25519 is unforgeable under chosen-message attacks, a delivery adversary cannot produce a valid publisher signature for a payload the publisher never signed. Package authenticity and integrity are independent of the delivery channel.

\paragraph{R2: Publisher grants limit package authority.} The wallet admits $P$ only if every referenced operation belongs to $H_p \subseteq H$. Admitted packages contain no executable code and cannot directly invoke operations outside $H_p$. The runtime maps handler outcomes through the graph rather than accepting endpoint-selected states. Acyclicity bounds uninterrupted action invocations; it does not verify the provider's business rules or the safety of every permitted sequence. Native handlers retain policy and authorization duties. Interrupted effects may repeat, and exact-definition resume additionally requires digest binding, which the distributed Swift driver lacks.

\paragraph{R3: Granted process changes require no wallet release.} A publisher may reorder, parameterize, add, or remove invocations in $H_p$ through a new signed package that still passes all admission checks. An operation in $H$ but outside $H_p$ requires a grant change. Supporting an operation outside $H$ requires a wallet update.

\paragraph{R4: Package declarations require end-to-end handler enforcement.} Admission requires non-empty claim sets and registered publisher origins. The admission checks constrain signed literals but do not establish confinement of protocol-selected claims and destinations. The current integration does not fully enforce the required native binding (Section~\ref{sec:implementation}), so R4 remains an implementation gap. Holder authorization alone cannot establish this binding or determine whether a claim is necessary for the service.

\paragraph{R5: The wallet rejects versions below its stored floor.} The wallet also rejects expired packages. The signature protects the package's asserted version floor, while trusted persisted state protects the wallet's stored floor. A delivery adversary may still withhold a newer package, so the wallet enforces its highest known floor rather than global freshness.

\paragraph{R6: The graph exposes network dependencies.} Network operations define an offline outcome. Path analysis identifies paths with no network-labeled operation before execution, assuming native handlers respect those labels. Actual offline execution also requires local inputs and any status data required by policy. A network-free denial path does not demonstrate successful offline check-in.

\paragraph{Privacy.} Wallet-local execution removes the need to report each local outcome to a remote orchestrator. Under the locality assumption, a network-free path sends no process-layer request after acquiring the package. Remote endpoints can still observe contacted operations and infer other steps; proximity presentations disclose to local verifiers. Timing and network metadata remain observable. We establish neither unlinkability nor resistance to traffic analysis.
\section{Implementation}
\label{sec:implementation}

We implemented \sysname as a Python reference system and integrated its runtime and validator into an iOS identity wallet.

\paragraph{Reference implementation.} The compiler, publisher, validator, runtime, and path analysis comprise about 1{,}040 non-comment lines of standard-library Python. The compiler consumes the existing BPMN export with additional package properties, end-event results, and gateway outcomes. Its four deterministic passes check structure, type-check literal parameters, resolve operations and locality, and verify graph metadata before signing.

\paragraph{Wallet integration.} The Swift integration comprises about 760 non-comment lines of Swift for package validation and storage, the bounded runtime, and the process driver, with 44 changed lines across six existing wallet files. Its recursive-descent JSON parser rejects duplicate keys, non-integer numbers, trailing data, and integers outside $[-(2^{53}-1),2^{53}-1]$. CryptoKit verifies signatures. The driver revalidates packages at entry and accepts reported outcomes only for the pending handler type. Run records store the package identifier, version, state, and terminal status, but no payload digest. The available Swift implementation therefore does not enforce the exact-definition resume check required in Section~\ref{sec:runtime}.

The distributed local reservation handler checks whether the credential is present; that check alone does not establish issuer validity or status. Presentation outcomes arrive from the wallet's native presentation flow. Payment, credential requests, device control, and credential management use holder-confirmed adapters. Native claim/destination binding remains incomplete. The benchmarks use predetermined outcomes to measure process-layer cost. They do not test production services or handler correctness.
\section{Evaluation}
\label{sec:evaluation}

We evaluate the authority boundary (RQ1), hotel-process fit and network dependencies (RQ2), and change admission and the cost of wallet-local processing (RQ3).

\paragraph{Workloads.} Check-in covers reservation checking, identity presentation, city tax and payment, room-key issuance, access activation, and failure notifications. Checkout presents the room key remotely and archives it locally. Long waits and credential lifecycle state remain outside packages (Section~\ref{sec:stations}). The hotel grant contains nine handlers; the fragments use eight. Synthetic chains of 10--1{,}000 tasks and decision trees of depth 2--10 produce 7--2{,}047 states after lifting the ordinary 64-state and 16{,}384-byte bounds.

\paragraph{Measurement setup.} Compilation and the Python reference ran on an Apple M2 Pro with 10 CPU cores (6 performance and 4 efficiency), 16\,GB RAM, macOS~26.6, and Python~3.14. Both compilers ran in the same process; we left the prototype compiler unmodified. After an untimed warm-up, we recorded medians over 200 reference compilations and validations, 50 signing runs, and 20--200 repetitions per workload in the compiler comparison. The Swift command-line validator used 5{,}000 repetitions for valid packages and 200 for synthetic scaling workloads.

Wallet measurements ran in the iOS test target on an \walletDevice{} with Apple A15, iOS~\walletOS{}, Swift~6.3, and a \walletBuild{} build. We report medians and 95th percentiles over 100--2{,}000 repetitions for ordinary operations. Scaling validation used 300 repetitions for up to 128 states and 30 for larger packages. The same target measured an ES256 signature (P-256 with SHA-256), an SD-JWT presentation with a key-binding JWT (KB-JWT), and BBS+ proof generation and verification. Both presentations disclosed three of eight attributes. Figure~\ref{fig:scalability-runtime}b also reports Swift validation on the development machine's iPhone~16 simulator. All other wallet timings came from the physical phone. The prototype baseline used its own installation and forced-state paths in the same target. We suppressed console output during all recorded compiler and wallet benchmarks. We used OpenAI ChatGPT and Codex both to prepare the manuscript and to write code for the evaluation. The tools helped us draft and revise passages, clarify terminology across sections, and edit figure captions. They also helped us write code to summarize recorded benchmark results and generate the plots. During revision, we used Codex to compare the reported hotel-update counts and wallet timings with the archived results. We take responsibility for the manuscript and its results.

\subsection{RQ1: Package and control-flow checks reject tested violations}

The validator rejected all \numAdv{} mutations of the signed hotel check-in package with the intended error code (Table~\ref{tab:adversarial}). Except when testing authenticity, we re-signed each mutation with the legitimate publisher key. Strict parsing rejected a duplicate state identifier, capability checks rejected revocation outside the hotel's grant, and lifecycle checks rejected version~3 after version~4 raised the floor. On the development machine and phone, the Swift validator matched the reference on all \numAdv{} mutations and both valid hotel packages.

\begin{figure}[!hb]
\centering
% Revised from archived results/compilation.json; eight accepted synthetic workloads.
% Transposed panels share BPMN node counts; unconnected points avoid implying
% a single scaling curve across different operation mixes and topologies.
\begin{tikzpicture}
\begin{groupplot}[
  group style={group size=2 by 1, horizontal sep=0.65cm, y descriptions at=edge left},
  scale only axis, width=0.35\columnwidth, height=3.0cm,
  xmode=log, ymode=log, ymin=8, ymax=5000,
  tick label style={font=\small}, label style={font=\small},
  legend style={font=\footnotesize, draw=none, fill=none, legend columns=1,
    at={(0.5,-0.32)}, anchor=north, row sep=1pt},
  legend cell align=left, grid=major, grid style={slate!25},
  every axis plot/.append style={only marks, mark size=1.9pt},
  title style={font=\small\bfseries, yshift=-3pt},
]
\nextgroupplot[title={(a) Compilation}, xlabel={time (ms)}, ylabel={BPMN nodes}]
\addplot[color=myorange, mark=square*] coordinates {(0.198395923,11) (0.204354059,12) (1.271375455,95) (1.4552715,102) (14.712104574,1002) (23.058521096,1002) (17.471437575,1002) (48.099062522,3071)};
\addlegendentry{prototype compiler}
\addplot[color=mygreen, mark=*] coordinates {(0.1106665,11) (0.136145973,12) (0.828083954,95) (1.078563044,102) (12.061291607,1002) (19.650499569,1002) (14.215625008,1002) (32.837103936,3071)};
\addlegendentry{\sysname compiler}
\nextgroupplot[title={(b) Output size}, xlabel={bytes}]
\addplot[color=myorange, mark=square*] coordinates {(1767,11) (2837,12) (16006,95) (26331,102) (264835,1002) (669270,1002) (407988,1002) (530868,3071)};
\addlegendentry{prototype statechart}
\addplot[color=mygreen, mark=*] coordinates {(1002,11) (1822,12) (6858,95) (14904,102) (148107,1002) (269440,1002) (178774,1002) (222506,3071)};
\addlegendentry{signed JWS}
\end{groupplot}
\end{tikzpicture}
\caption{Eight synthetic workloads: (a) median compilation time without signing; (b) prototype statechart and signed JWS bytes. Shared vertical axis: BPMN nodes. All axes are logarithmic; equal node counts can differ in operation mix.}
\Description{Two scatter plots share a logarithmic BPMN-node vertical axis. The horizontal axes show median compilation milliseconds and output bytes. Eight synthetic workloads compare the prototype compiler and statecharts with SovereignSteps compilation and signed JWS packages. No fitted curve is shown.}
\label{fig:scalability}
\end{figure}
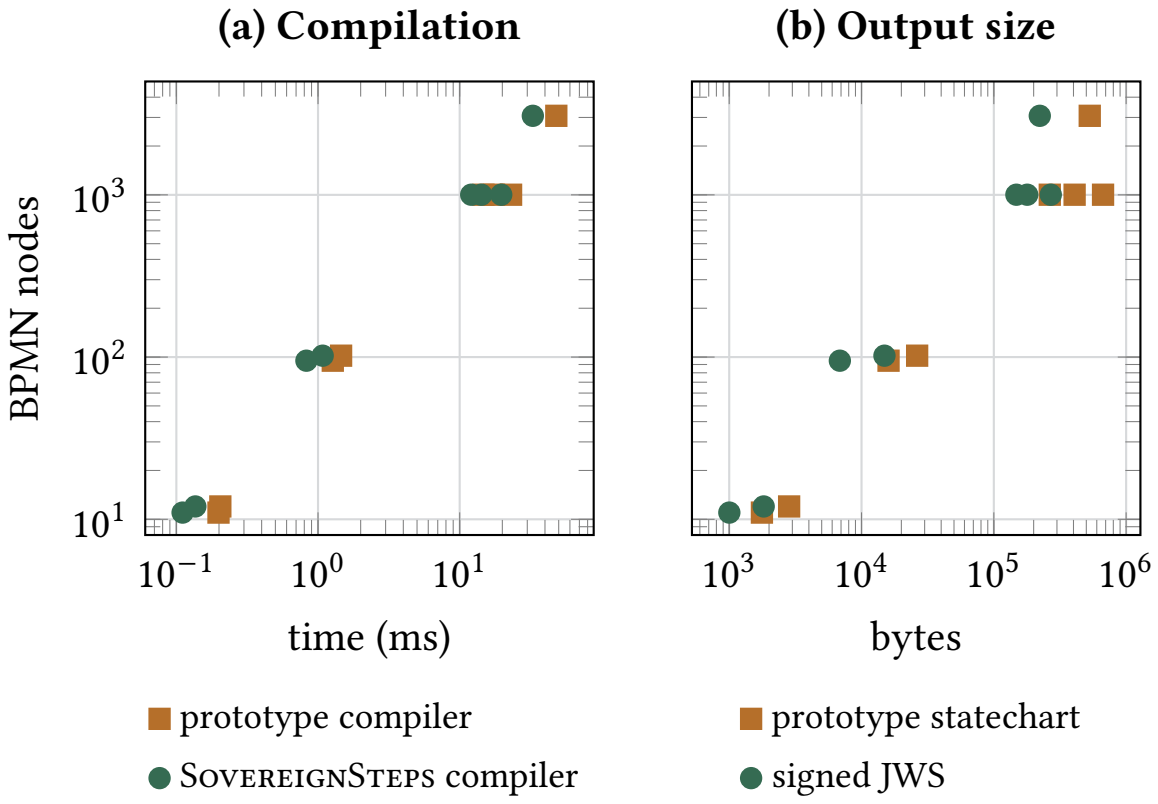

% Generated by artifact/run_evaluation.py -- do not edit by hand.
\begin{table}[!htb]
\centering
\footnotesize
\caption{Package mutations and compiler rejections. The R4 tests checked declared claims and origins at admission.}
\label{tab:adversarial}
\setlength{\tabcolsep}{3pt}
\begin{tabularx}{\columnwidth}{@{}lXcr@{}}
\toprule
Invariant & Mutations & Req. & Rejected \\
\midrule
Authenticity & modified payload, untrusted key, forged signature, stripped signature, foreign namespace & R1 & 5/5 \\
Schema/lifecycle & unsupported schema, expired, rollback, superseded version & R2, R5 & 4/4 \\
Structure & duplicate state key, bad initial state, dangling transition, unreachable state, retry loop & R2 & 5/5 \\
Typing & undeclared outcome, missing parameter & R2 & 2/2 \\
Capability & unknown action, handler outside grant, unregistered origin, empty disclosure, unmapped offline, state bound & R2, R4, R6 & 6/6 \\
\midrule
Total & 22 mutations of the signed package & & 22/22 \\
Compiler & 19 models with one unsupported construct & R2, R6 & 19/19 \\
\bottomrule
\end{tabularx}
\end{table}

\begin{figure}[t]
\centering
% Revised layout; recorded coordinates retained for hotel and synthetic workloads.
% Ordinary transit/student fixture points removed to match manuscript scope.
\begin{tikzpicture}
\begin{groupplot}[
  group style={group size=2 by 1, horizontal sep=1.3cm},
  scale only axis, width=0.31\columnwidth, height=3.0cm,
  tick label style={font=\small}, label style={font=\small},
  legend style={font=\footnotesize, draw=none, fill=none, legend columns=1,
    at={(0.5,-0.34)}, anchor=north, row sep=1pt},
  legend image post style={xscale=0.55},
  legend cell align=left, grid=major, grid style={slate!25},
  every axis plot/.append style={line width=1.0pt},
  title style={font=\small\bfseries, yshift=-3pt},
]
\nextgroupplot[title={(a) Revocation}, xlabel={authored tasks $k$}, ylabel={revocation states},
  xmin=-0.3, xmax=6.3, ymin=-0.6, ymax=6.6, xtick={0,2,4,6}, ytick={0,2,4,6}]
\addplot[color=myblue, solid, mark=*, mark size=1.7pt] coordinates {(0,0) (1,1) (2,2) (3,3) (4,4) (5,5) (6,6)};
\addlegendentry{both: sequence flow}
\addplot[color=myred, dashed, mark=square*, mark size=1.7pt] coordinates {(0,0) (1,0) (2,0) (3,0) (4,0) (5,0) (6,0)};
\addlegendentry{prototype: event}
\node[font=\small, color=slate, anchor=north west, align=left] at (rel axis cs:0.03,0.97) {\sysname\\rejects event\\subprocesses};
\nextgroupplot[title={(b) Validation}, xlabel={package states $|S|$}, ylabel={time ($\mu$s)}, xmode=log, ymode=log,
  legend style={legend columns=1, column sep=3pt},
  extra x ticks={64}, extra x tick labels={}, extra x tick style={grid=major, grid style={myred, dashed, line width=0.7pt}}]
\addplot[color=slate, only marks, mark=square, mark size=1.6pt, line width=0.85pt] coordinates {(7,141) (11,223) (63,755) (101,1.6e+03) (1001,1.58e+04) (1001,1.92e+04) (1001,2.81e+04) (2047,2.37e+04)};
\addlegendentry{CLI}
\addplot[color=slate, only marks, mark=square*, mark size=1.8pt, forget plot] coordinates {(6,172) (12,327)};
\addplot[color=myblue, only marks, mark=triangle, mark size=1.6pt, line width=0.85pt] coordinates {(7,138) (11,218) (63,721) (101,1.53e+03) (1001,1.49e+04) (1001,1.8e+04) (1001,2.64e+04) (2047,2.23e+04)};
\addlegendentry{simulator}
\addplot[color=myblue, only marks, mark=triangle*, mark size=1.8pt, forget plot] coordinates {(6,166) (12,318)};
\addplot[color=mygreen, only marks, mark=o, mark size=1.6pt, line width=0.85pt] coordinates {(7,144) (11,233) (63,768) (101,1.64e+03) (1001,1.6e+04) (1001,1.92e+04) (1001,2.86e+04) (2047,2.33e+04)};
\addlegendentry{phone}
\addplot[color=mygreen, only marks, mark=*, mark size=1.8pt, forget plot] coordinates {(6,173) (12,331)};
\end{groupplot}
\end{tikzpicture}
\caption{(a) Sequence-flow revocation tasks are retained; event-subprocess tasks are omitted by the prototype and rejected by \sysname. (b) Median validation on Swift CLI, host-based iPhone~16 simulator, and iPhone~13~Pro. Filled/open markers: hotel/synthetic packages. Panel (b) uses log axes. Its dashed line marks the 64-state bound.}
\Description{Two plots show emitted revocation states and validation time. Both compilers retain sequence-flow revocation tasks. The prototype emits no revocation state for event subprocesses, which SovereignSteps rejects. Validation compares the command-line, simulator, and phone platforms, with the 64-state bound marked.}
\label{fig:scalability-runtime}
\end{figure}
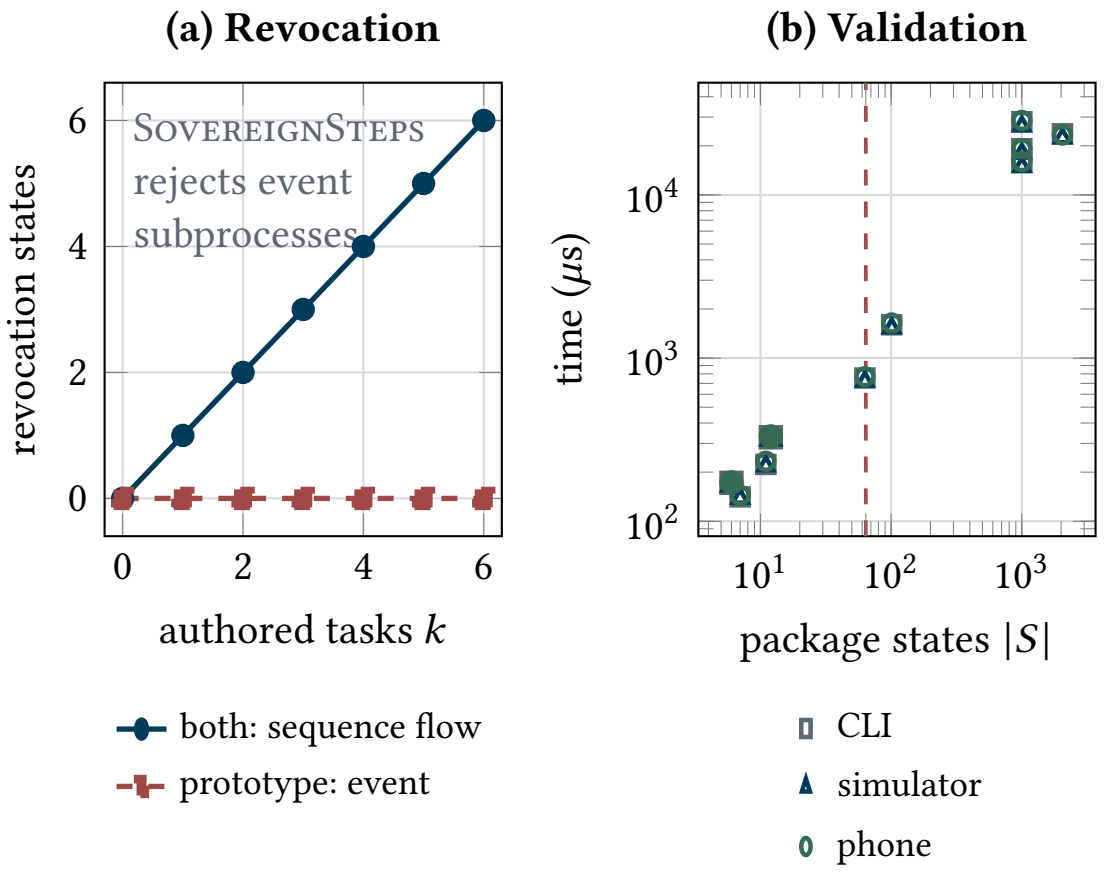

The compiler rejected all \numNeg{} unsupported models with the intended diagnostic. In \numNegExclusive{} cases, it reported no additional error. The compiler also rejected the unmodified hospitality export and identified four offending elements. We varied the number of sequence-flow revocation tasks from zero to six. Both compilers emitted one revocation state per task (Figure~\ref{fig:scalability-runtime}a). Inside an event subprocess, the prototype silently omitted the revocation tasks. \sysname rejected the unsupported subprocess rather than emitting a process that silently lost revocation behavior. Rejection makes the missing lifecycle operation visible to the modeler; the test does not establish a native revocation implementation or grant revocation to the hotel.

Runtime tests replayed the nine explicit check-in graph paths and three checkout graph paths with predetermined handler outcomes. All 12 reached their predicted terminal states and produced the predicted numbers of network-operation dispatches. A verifier response specifying a target state, rather than a handler outcome, stopped before a protected operation. A declared but unmapped outcome also stopped the run. The wallet driver rejected expired packages and versions below a raised floor at its next entry, ignored outcomes from nonpending handlers, and retained the floor across a package-store restart. The replay tests the generated packages.

\paragraph{Native-binding and recovery limits.} Package admission alone cannot exclude a protocol request for a claim absent from the signed list or a presentation POST to an unregistered response URI. Both cases require native checks before disclosure or transmission. An interruption after an external effect but before recording completion can permit that effect to repeat on resume. The scenarios describe enforcement obligations and a recovery risk, not independently verified outcomes of additional iOS or fault-window tests; their records are unavailable in the public artifact. The Python/Swift integer-range discrepancy is inspectable: Python accepts $2^{53}$, whereas Swift caps integers at $2^{53}-1$. Agreement on the recorded vectors therefore does not establish parser equivalence.

\subsection{RQ2: Both hotel fragments fit the bounds and expose network dependencies}
The unmodified hospitality export contained unsupported intermediate events and an event-based gateway. We modeled check-in and checkout as two separate fragments. We compiled and validated both within the state and byte bounds using only capabilities already granted to the hotel (Table~\ref{tab:packages}).

\begin{table}[!ht]
\centering
\footnotesize
\caption{Hotel fragments. $L/N$: local/network actions; Bytes: signed JWS. Offline: network-free/all graph paths. Silent: network-free/all failure paths (deny or error). Remote: network/all successful-path actions. Unmapped outcomes are outside these counts.}
\label{tab:packages}
\setlength{\tabcolsep}{3.2pt}
\begin{tabular}{@{}lrrcrccc@{}}
\toprule
Process & $|S|$ & $|T|$ & $L/N$ & Bytes & Offline & Silent & Remote \\
\midrule
Hotel check-in & 12 & 16 & 5/3 & 3{,}041 & 1/9 & 1/8 & 3/6 \\
Hotel checkout & 6 & 5 & 2/1 & 1{,}386 & 0/3 & 0/2 & 1/2 \\
\bottomrule
\end{tabular}
\end{table}

Path analysis identified one network-free check-in path among nine: local denial when no reservation credential is available. The successful path contains six operations, three of which are classified as remote. Checkout has no network-free graph path because it begins with remote room-key presentation; success then requires local archival. The counts follow explicit transitions; unmapped handler outcomes terminate separately in error. Local inputs and accurate handler locality are prerequisites for actual offline execution, and neither successful hotel path is network-free.

For an architectural comparison, consider a backend that selects the next step after receiving every operation's outcome. The backend would receive eight outcomes across the two successful paths: six for check-in and two for checkout. Wallet-local execution dispatches four network operations: three for check-in and one for checkout. These counts describe outcome reports and operation dispatches, respectively. Removing remote orchestration of local steps reduces direct outcome reporting. Nearby verifiers, contacted endpoints, and traffic observers can still learn information about execution.

\subsection{RQ3: Seven hotel-process change classes were admitted without a wallet release}

We tested eight hotel-change classes: credential type, disclosed claims, user-facing text, lifecycle metadata, reordering or inserting a granted local operation, city-tax removal, and biometric matching as a new device operation. We applied each change where meaningful, incremented the package version, re-signed it, and validated it against the unchanged hotel profile.

\begin{table}[t]
\centering
\footnotesize
\caption{Change admission under the unchanged hotel profile. Accepted counts change--fragment instances. Offline counts instances with a changed number of network-free paths, not a changed fraction.}
\label{tab:changes}
\setlength{\tabcolsep}{3pt}
\begin{tabular}{@{}lcc@{}}
\toprule
Change & Accepted & Offline \\
\midrule
Required credential type & 2/2 & 0 \\
Disclosed claim set & 2/2 & 0 \\
User-facing text & 2/2 & 0 \\
Expiry and version & 2/2 & 0 \\
Reorder existing operations & 2/2 & 1 \\
Insert existing local operation & 2/2 & 0 \\
Remove city-tax module & 1/1 & 0 \\
New device operation & 0/2 & 0 \\
\bottomrule
\end{tabular}
\end{table}

Under the unchanged grant, 13 of 15 tested instances passed across seven change classes (Table~\ref{tab:changes}). Module removal applies only to check-in. Admission supports package-local updates for those cases, not a success probability for arbitrary changes. Biometric matching failed in both fragments until its handler and grant were declared; execution was not tested.

Admission does not preserve offline behavior. Reordering placed check-in\textquotesingle{}s local denial after a network operation, reducing network-free paths from 1/9 to 0/9. Static analysis detected the change before execution. An admitted package update can change when connectivity is required without adding a capability. For both versions, update reviews should check publisher permissions and identify the first operation on each path that needs a network connection.

\paragraph{Scaling costs.} Compilation time increased with BPMN node count across the eight measured workloads (Figure~\ref{fig:scalability}a). The median compilation time was lower for \sysname than for the prototype on all eight workloads. Given the variation across measurements, the observed differences do not establish a compiler speedup. Prototype statecharts were \compSizeJwsMin--\compSizeJwsMax{} times as large as signed packages and \compSizeMin--\compSizeMax{} times as large as unsigned payloads (Figure~\ref{fig:scalability}b). Python signing added \pySignMs\,ms; prototype outputs were unsigned.

Validation time generally increased with state count on all three platforms (Figure~\ref{fig:scalability-runtime}b), with costs differing by operation mix. On the phone, the \walletStressMinStates{}-state workload took \walletStressMinUs\,$\mu$s and the \walletStressMaxStates{}-state workload took \walletStressMaxMs\,ms. At 1{,}001 states, the three operation mixes took 16.0--28.6\,ms; the presentation chain was the slowest workload. The synthetic measurements characterize scaling beyond the ordinary admission bounds. Under those bounds, checkout and check-in were validated in 173 and 331\,$\mu$s, respectively, with 95th percentiles of 189 and 353\,$\mu$s. Ed25519 verification took \walletVerifyUs\,$\mu$s.

\begin{figure}[t]
\centering
% Rendered from results/wallet_ios.json without pre-rounding the coordinates.
% Numeric labels round to whole microseconds except the sub-microsecond transition.
\begin{tikzpicture}
\begin{axis}[
  scale only axis, width=0.43\columnwidth, height=3.9cm,
  xmode=log, log basis x=10, xmin=0.2, xmax=3000000,
  xlabel={time ($\mu$s, log scale)}, ylabel={Operation},
  symbolic y coords={{BBS2023 (Rust, Android)},{SD-JWT (Android)},{BBS+ verification},{BBS+ proof, 8 attributes},{SD-JWT + key binding},{ES256 signature},{prototype: forced step},{prototype: store statechart},{outcome + revalidate + persist},{package install},{package validation},{runtime transition}},
  ytick={{BBS2023 (Rust, Android)},{SD-JWT (Android)},{BBS+ verification},{BBS+ proof, 8 attributes},{SD-JWT + key binding},{ES256 signature},{prototype: forced step},{prototype: store statechart},{outcome + revalidate + persist},{package install},{package validation},{runtime transition}},
  y axis line style={draw=none}, ytick style={draw=none},
  tick label style={font=\footnotesize}, label style={font=\footnotesize},
  yticklabel style={font=\footnotesize, align=right},
  legend style={font=\scriptsize, draw=none, fill=none, at={(0.0,-0.18)}, anchor=north, legend columns=2, column sep=2pt},
  legend cell align=left, grid=both, grid style={slate!25}, enlarge y limits=0.08,
  legend image post style={xscale=0.6},
  point meta=explicit symbolic,
  nodes near coords={\pgfplotspointmeta},
  every node near coord/.append style={anchor=west,xshift=3pt,font=\footnotesize,color=black},
]
\addplot[only marks,mark=*,mark size=2.4pt,color=myblue] coordinates
{(0.458333,{runtime transition})[0.458] (330.666,{package validation})[331] (368.292,{package install})[368] (525.084,{outcome + revalidate + persist})[525]};
\addlegendentry{\sysname}
\addplot[only marks,mark=square*,mark size=2.4pt,color=slate] coordinates
{(1986.875,{prototype: store statechart})[1,987] (175.166,{prototype: forced step})[175]};
\addlegendentry{prototype engine}
\addplot[only marks,mark=diamond*,mark size=2.4pt,color=myorange] coordinates
{(120.334,{ES256 signature})[120] (672.417,{SD-JWT + key binding})[672] (6745.083,{BBS+ proof, 8 attributes})[6,745] (7309.5,{BBS+ verification})[7,310]};
\addlegendentry{credential operation}
\addplot[only marks,mark=o,mark size=2.4pt,color=slate] coordinates
{(24000,{SD-JWT (Android)})[24,000] (189000,{BBS2023 (Rust, Android)})[189,000]};
\addlegendentry{Lagos et al. means}
\end{axis}
\end{tikzpicture}
\caption{Process and credential-operation medians on \walletContextDevice{} ($\mu$s, log axis). Outcome processing includes revalidation and persistence. Hollow markers show external Android means: ten attributes, 80\% disclosed~\cite{lagos2026measuring}. Hardware and workloads differ.}
\Description{Dot plot on a logarithmic time axis comparing \sysname wallet operations, prototype operations, credential operations, and previously reported presentation costs.}
\label{fig:context}
\end{figure}
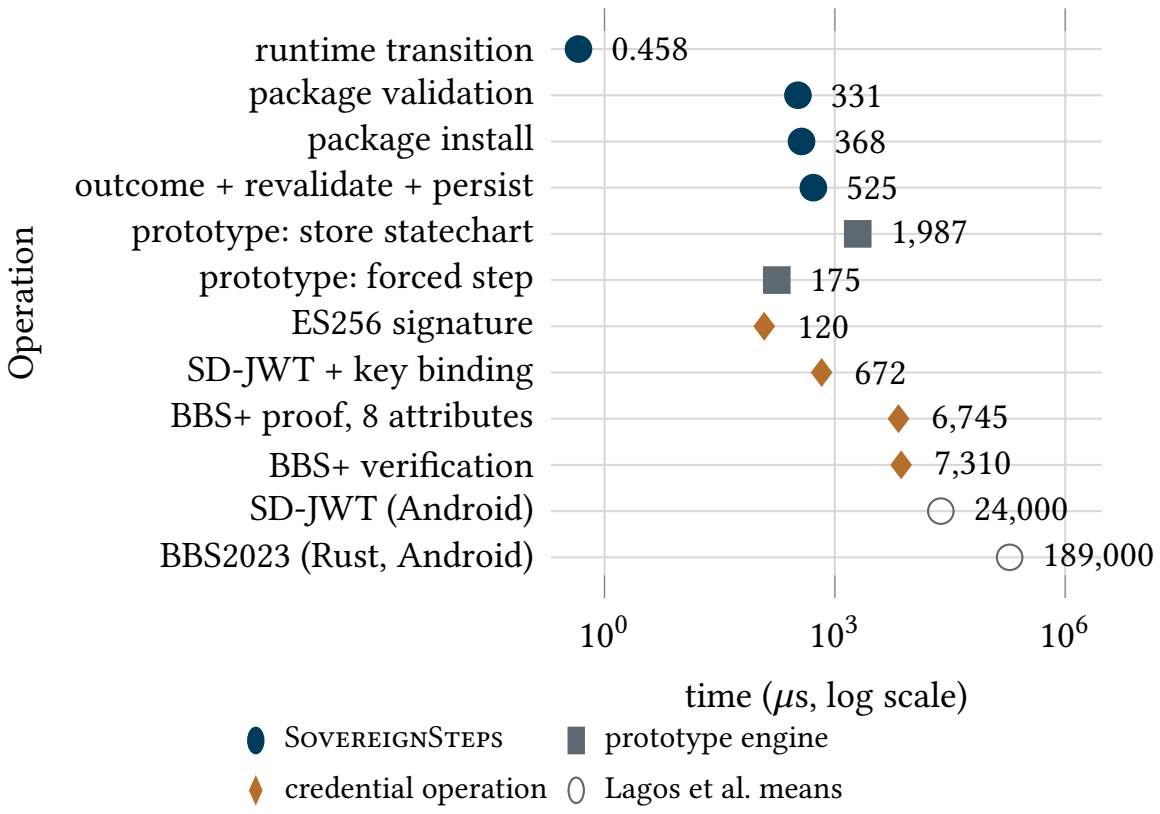

\paragraph{Wallet costs.} Figure~\ref{fig:context} compares process costs with credential operations on the same phone. Installing the signed check-in package took \walletCheckinInstallUs\,$\mu$s. The prototype decoded and stored its broader 17-state, \walletProtoStatechartKB\,kB hospitality statechart in \walletProtoInstallUs\,$\mu$s. Different process contents, representations, and parsing work prevent attributing the timing difference to authentication or representation alone.

The measured process step rereads and validates the package, handles a reported outcome or scripted confirmation, advances the runtime, and persists the run. We pooled 1{,}000 calls across 200 successful check-ins after 20 warm-up runs. The median was 525\,$\mu$s and the 95th percentile 639\,$\mu$s, approximately 0.5 and 0.6\,ms. Separate component benchmarks measured 334\,$\mu$s for revalidation and 97\,$\mu$s for persistence; their medians need not sum to the pooled step median. On both hotel success paths, the median runtime cost per transition was about 0.46\,$\mu$s without handler work. The distributed driver stores the encoded record with \code{UserDefaults.set}; the benchmark does not establish crash-durable completion. The step median was 3.0 times the prototype step median of 175\,$\mu$s. The prototype did not revalidate the package.

On the same phone, an ES256 signature took \walletEsSignUs\,$\mu$s, an SD-JWT presentation with key binding took \walletSdjwtPresentMs\,ms, a BBS+ proof took \walletBbsProofMs\,ms, and BBS+ verification took \walletBbsVerifyMs\,ms. Both presentation operations exceeded the complete process step; the standalone ES256 signature cost less. The Android measurements reported in Figure~\ref{fig:context} used different hardware and protocol configurations~\cite{lagos2026measuring}; they provide context rather than a direct performance comparison. The timings characterize local process and credential operations on this phone. The step ends once the wallet persists its new state, not when the guest completes check-in. The measurements therefore exclude the time a guest spends interacting with the wallet or waiting for responses from credential, payment, or access services.

\subsection{Threats to validity}

\emph{Construct validity.} Predetermined outcomes isolate process costs from network delays, user interaction, and service adapters. Path analysis identifies network dependencies, not complete offline service operation or measured privacy. Change tests check admission under a fixed profile.

\emph{Internal validity.} In the frozen Python run, standard deviations reached \pyValidateCvMaxPercent\% of the median for validation and signing and \pyCompileCvMaxPercent\% for compilation. An additional archived run reached 62\% for validation. The compiler comparison reached \compCvMaxPercent\%. On the phone, they were at most about \walletCoreCvPercent\% for ordinary validation, installation, process steps, and credential presentations, about \walletProtoStepCvPercent\% for the prototype step, and up to about \walletEsCvPercent\% for ES256 signing. Two additional release runs reproduced hotel validation, installation, and process step medians within 8\%. SD-JWT presentation varied by up to 18\%; separately timed persistence ranged from 12--13\,$\mu$s to about 97\,$\mu$s across runs. Variation across runs limits interpretation of the component timings. We measured neither energy nor memory.

\emph{External validity.} Two hospitality fragments on one phone cannot establish general coverage or cross-device performance. The change taxonomy is not exhaustive. Negative tests establish neither parser memory safety nor native-handler correctness.

\emph{Reproducibility.} The public artifact~\cite{sovereignsteps-artifact} supplies reference code, fixtures, archived summaries, and numerical generators. Hotel results are subsets of its broader suite; Python timings use the documented frozen run, with the higher-dispersion rerun archived. The host wallet, raw per-trial samples, and additional native-binding and fault-window records are absent. The distributed Swift source lacks digest-bound resume. Readers can rerun the reference checks and regenerate the tables from archived summaries. They cannot recompute the timing statistics from individual trials or independently rerun the complete integrated iOS evaluation from this snapshot.
\section{Related Work}
\label{sec:related}

\paragraph{Identity wallets and process-aware identity.} Prior work integrates self-sovereign identity into cross-organizational processes~\cite{abid2025privacy} or uses process context to determine which attributes a holder discloses~\cite{liu2026process}. Those studies examine how identity exchanges participate in a larger business process. \sysname addresses a different boundary: a provider defines process flow within a wallet-local fragment, while the wallet retains authority over package admission and capability execution.

\paragraph{Mobile process execution and server-driven applications.} Sliver addresses resource-constrained mobile execution of Business Process Execution Language workflows~\cite{hackmann2006sliver}; Peng et al. assign processes from cloud to mobile devices for disconnected execution~\cite{peng2014cloud}. Server-driven apps can change behavior between releases~\cite{sharma2025freeflow}. Local execution and release-independent logic are thus established capabilities. \sysname studies the additional wallet-specific boundary between publisher-defined flow and protected native operations: package admission checks publisher grants, while native handlers retain policy and holder authorization.

\emph{Process expressiveness and confinement.}
BPMN supports substantially richer process constructs~\cite{bpmn2014}. Trigger-action systems similarly compose predefined operations, and prior security analyses show that interactions among automation rules can create unsafe behavior~\cite{wang2019trigger}. \sysname restricts the process language to a finite, typed, acyclic state machine that the wallet validates before admission. The restriction bounds invocation structure; it does not make every composition of granted operations safe.

\emph{Workflow authorization and runtime enforcement.}
Workflow security research constrains which users or roles may execute process tasks and enforces such constraints during execution~\cite{bertino1999, wang2010,bertolissi2015}. \sysname constrains provider-supplied processes to granted capabilities; native handlers control protected operations.
\section{Discussion}
\label{sec:discussion}

\paragraph{Process sovereignty trades expressiveness for control.} Reordering granted operations can remove the only network-free check-in path. Restricted BPMN enables validation and bounded execution. Local outcomes need no remote orchestration, but contacted endpoints and observers can still infer process progress.

\paragraph{Fit with eIDAS~2.0.} Process packages do not replace native wallet responsibilities. Consent, relying-party checks, logging, assurance, and credential validity remain with wallet components, issuers, and verifiers. Table~\ref{tab:eidas} maps selected obligations to relevant components without claiming legal conformity~\cite{eidas2024,eudi_arf}. A process-publisher grant does not replace EUDI relying-party registration.

% Keep every manuscript table within one column.
\begin{table}[t]
\centering
\footnotesize
\caption{Illustrative mapping of selected EUDI Wallet obligations to relevant components. The mapping does not establish legal conformity or certification~\cite{eidas2024}.}
\label{tab:eidas}
\setlength{\tabcolsep}{2pt}
\begin{tabularx}{\columnwidth}{@{}p{.58in}p{.88in}X@{}}
\toprule
Provision & Obligation & Relevant component \\
\midrule
5a(4)(a) & Selective disclosure & Native presentation policy and holder consent \\
5a(5)(c), 5b & Relying-party checks & Native relying-party validation \\
5a(4)(d) & Transaction log & Native wallet log \\
5a(16) & Tracking safeguards & Credential and channel privacy mechanisms \\
5a(9) & Wallet revocation & Member State and wallet provider \\
5a(11), 5c & Assurance and certification & Wallet implementation of $H$, validator, and runtime \\
\bottomrule
\end{tabularx}
\end{table}

\paragraph{Enforcement and deployment limits.} R4 requires binding actual claims and all protocol destinations to wallet policy and package constraints. Swift also needs digest-bound resume; reference and Swift integer ranges differ. Recovery remains outside the runtime: if payment succeeds but room-key issuance fails, or its package expires or is retired, the adapter or service must reconcile the transaction. We specify no compensation protocol and demonstrate neither refunds nor prevention of a second charge in a fresh run. Interrupted effects may repeat. Publisher-key rotation and revocation remain unresolved; version floors cannot reveal withheld updates. Parallel, cyclic, and multi-party processes exceed the profile. Applicability beyond hospitality and production operation of the confirmed adapters remain untested.
\section{Conclusion}
\label{sec:conclusion}
\sysname lets providers revise wallet processes without expanding their grants. In two hotel fragments, 13 of 15 tested updates passed admission without a wallet release. Reordering removed the only offline denial path in check-in, showing that an unchanged grant does not preserve offline behavior. On an iPhone~13~Pro, scripted outcome processing took a median of 0.5\,ms, including revalidation and persistence. The results support bounded admission and control flow, not end-to-end confinement. Future work should bind disclosures and destinations to the signed package, verify its digest on resume, and flag updates that remove offline paths before deployment.

\begin{acks}
This work was conducted at TU Berlin’s SNET group, which is part of T-Labs, the university’s public-private partnership with Deutsche~Telekom~AG.
\end{acks}

\balance
\bibliographystyle{ACM-Reference-Format}
\bibliography{references}

\end{document}